# Formulation of Synced Parallel Control Paths on the Direct Control Scheme for Seamless Grid-Forming/Grid-Following Transitions of Multiple Inverters

Fariba Fateh, *IEEE Senior Member,* Behrooz Mirafzal, *IEEE Senior Member*
*University of South Carolina*

***Abstract* — The Control-Sync method builds on the direct control scheme for grid-forming (GFM) inverters, in which decoupled phase-angle and voltage-amplitude paths drive the PWM generator without inner current loops. In Control-Sync, the GFM and grid-following (GFL) controllers run simultaneously: the inactive controller runs in the background and is kept aligned with the active one, so the inverter can transition smoothly between modes (GFL→GFM and GFM→GFL). Because the direct scheme has no inner current loop to suppress inrush currents, current limiting during short-circuit faults or low-impedance conditions is achieved by reducing the voltage magnitude through a nonlinear feedforward path. This paper analyzes the mode transition of Control-Sync under the direct scheme and derives a type-2 synchronization law with frequency-state transfer. Unlike the type-1 law at the same bandwidth, it eliminates the steady-state angle offset and keeps the angle and frequency references continuous through the transition; the output power is also continuous when the local load matches the pre-islanding export. The method is then extended to a microgrid of N inverters. Hardware results from a three-inverter microgrid show a GFL→GFM transition with only a brief power deviation of about 0.04 kW, and numerical results evaluate the type-2 law and the multi-inverter rules.**

## I. INTRODUCTION

Inverter-based resources typically follow the utility grid, but they should ideally form an island after an outage and reconnect without disturbing the loads [1]-[5]. This requires inverters that can both sustain the island and transition smoothly between the grid-connected and islanded modes. To sustain the island, decentralized droop control [6]-[9] shares the loads without communication, but the resulting frequency deviation is usually removed by communication-based secondary control [8], [10], [11]. Virtual-synchronous-machine control [12], [13] and other GFM methods [14], [15] have also been developed. Regardless of the method, inverter-formed microgrids are weak grids, typically with low inertia [16]-[18], in which pulse loads and inrush currents are a central constraint [19], [20]. For the mode transitions, seamless transfer has been achieved using indirect current control [21] and generalized control of parallel inverters [22], while reconnection has been achieved through active synchronization [23].

In the direct control scheme, the phase-angle and voltage-amplitude references feed the modulator without inner current loops [24]-[26]. This team has also addressed inrush mitigation [27], [28], frequency restoration [29], seamless transitions [30], [31], synchronization of GFM inverters [32], and direct phase-angle detection [33]. Control-Sync [34] combines these results through synchronized parallel control paths [35], implemented as universal-inverter firmware [36] and used for autonomous outage ride-through and communication-free reconnection [37], [38]; a related single-controller approach is presented in [39]. Unlike [21] and [22], which rely on inner current loops to absorb a reference step at the transfer, and [39], which avoids mode switching by using a single controller, Control-Sync switches between two complete controllers and must therefore align them before the transitions (GFL→GFM and GFM→GFL).

However, Control-Sync has been formulated in [34], [35] only with a type-1 synchronization law. Here, the type of a synchronization law refers to the number of integrators in its angle loop, following the classical control definition. A type-1 law tracks a constant reference angle with zero error, but when the grid and droop frequencies differ, the reference angle drifts steadily, and the law settles with a constant angle offset. A type-2 law adds an integral action on the angle error, which removes this offset. On the direct scheme, where no inner current loop smooths a reference step, three questions remain open. *First*, the steady angle offset of the type-1 law appears directly as a current transient at a mode transition made against a stiff grid. *Second*, angle wrapping, frequency continuity after the transition, and the limits of the inactive path have not been addressed. *Third*, the extension to multiple inverters without communication, where restoration and resynchronization interact through droop, has not been formulated. Type-2 loops [43], bumpless state transfer [44], and leaky secondary control [45] are each established; what is new here is their formulation on the direct scheme, where no current loop absorbs a residual mismatch, and the interaction of restoration and resynchronization among N inverters. Thus, the contributions of this paper are:

1. *Transition analysis and type-2 synchronization* (Sections II–III): A closed-form transition current is derived, and the type-1 law is shown to leave a steady angle offset proportional to the grid-droop frequency difference. A type-2 law with frequency-state transfer removes this offset at the same bandwidth and keeps the angle and frequency references continuous through the transition (C2, C3). The conditions under which (6) applies, and under which the output power is also continuous, are stated.

2. *Multi-inverter formulation* (Section IV): The method is extended to N inverters without communication, with closed-form rules for leaky frequency restoration (M1), a resynchronization gain scaled by the grid-sensing participation factor (M2), and local-measurement transition logic (M3).
3. *Implementation refinements* (Section III): a wrapped phase-angle error (C1), and identical limits on active and inactive paths (C4), as required for firmware.

## II. Control-Sync on the Direct Scheme

### *A. The Direct GFM Path*

In the direct scheme [24], [25], the GFM path of an inverter generates the angle and amplitude references directly. The symbols follow Fig. 1, and the inverter index $i$ is omitted until Section IV. With droop control,

$$\Delta\omega = -m_P \Delta P - \frac{k_r}{s}\Delta\omega \tag{1}$$

with $\Delta P = P - P^*$, and the angle and voltage amplitude are obtained as

$$\theta_{GFM} = \int \omega^* dt, \;\; \omega^* = \omega_n + \Delta\omega \tag{2}$$

and

$$V_{GFM} = G_v(s)\left(V_n - m_Q \Delta Q - V_{pcc}\right) - \Delta v_t \tag{3}$$

where $G_v(s)$ is a PI controller, $\Delta v_t$ is the transient voltage reduction for inrush mitigation [25], [28], and $\Delta Q = Q - Q^*$. The first term in (1) is the droop, with $G_\omega = m_P$ in Fig. 1. The second term is the frequency restoration of Fig. 1: it integrates $\Delta\omega$ with the gain $k_r$ and subtracts the result from the droop term. This path is activated only after the power-sharing transient is over; while it is inactive, its integrator is reset to zero. Virtual-inertia control can replace the droop term with the same steady-state droop. Unlike in [25], $P^*$ is retained in (1), as in Fig. 1: it is required for the continuous power reference through the transition of Section III.

### *B. Synchronized Paths*

The GFL path follows the detected grid angle $\theta_{pcc}$, obtained, as reviewed in [40], by direct detection [33] or a phase-locked loop [41] (the PLL in Fig. 1), plus the power-control offset $\delta$:

$$\theta_{GFL} = \theta_{pcc} + \delta, \;\; \dot{\delta} = k_\delta (P^* - P) \tag{4}$$

Fig. 1 shows how the two paths are synchronized. The active path drives the modulator, so $\theta_{inv}^*$ is $\theta_{GFM}$ in GFM mode ($n = 1, u = 1$) and $\theta_{GFL}$ in GFL mode ($n = 0, u = -1$). The inactive path keeps running in the background and is pulled toward the active one by the angle error $e_\theta$. While the island is separated, $\theta_{pcc}$ is the angle detected at the inverter terminals, i.e., the microgrid angle. With $\bar{n} = 1 - n$ and $\bar{u} = -u$, the gains $\bar{n}\bar{u}k_\theta$ and $nuk_P$ feed $e_\theta$ back only to the inactive path, and $u$ sets its sign so that it is always the active angle minus the inactive one. $G_\theta$ and $G_P$ are taken here as the integrators $1/s$ and $k_\delta/s$. With these constant gains, the correction is the type-1 law of [35]. In GFL mode, the inactive GFM path follows $\theta_{GFL}$:

$$\dot{\theta_{GFM}} = \omega^* + k_\theta e_\theta, \;\; e_\theta = \theta_{GFL} - \theta_{GFM} \tag{5a}$$

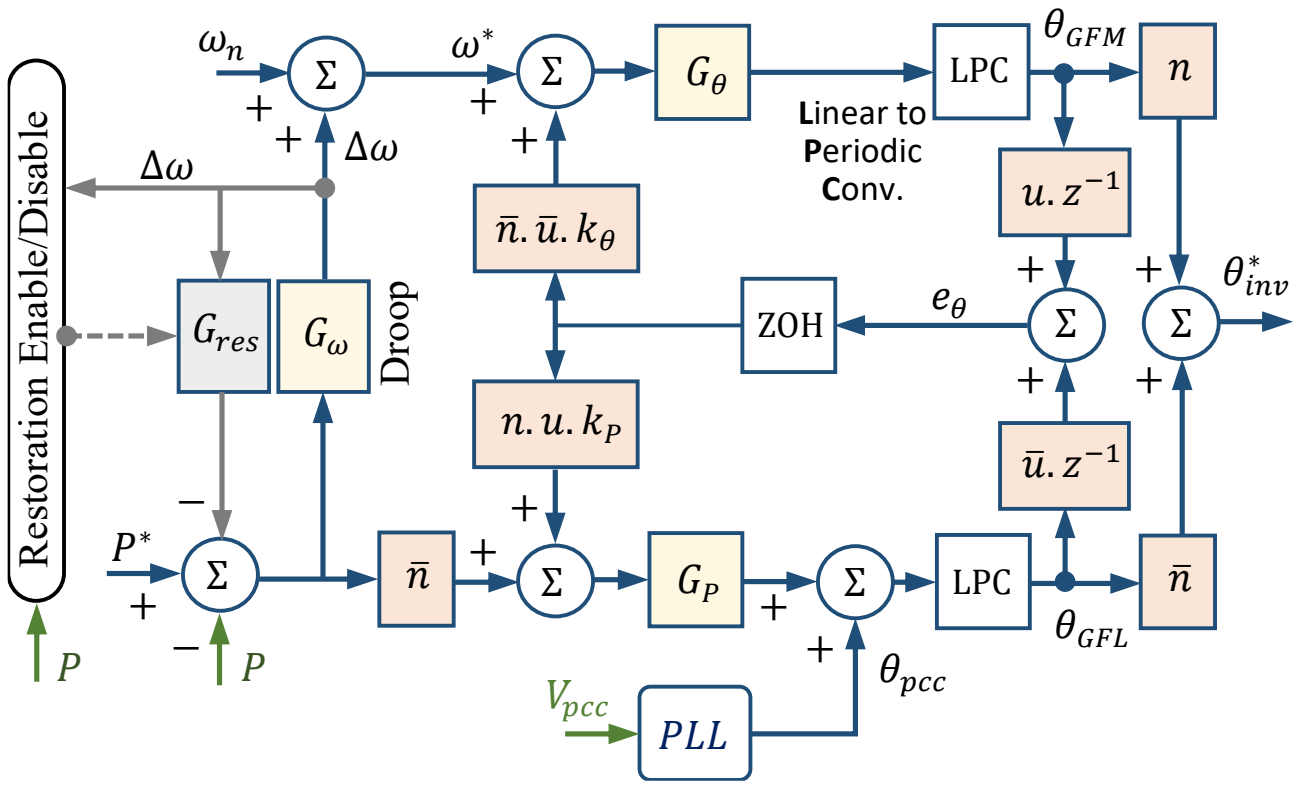

**Fig. 1**. The control-synced method for the reference angle generation in a universal inverter; in this scheme, $n \in \{0,1\}$ and $u \in \{1,-1\}$, when in GFM mode: $n = 1$, $u = 1$, and in GFL mode: $n = 0$, and $u = -1$ [49].

In GFM mode, the inactive GFL path follows $\theta_{GFM}$:

$$\dot{\delta} = k_\delta k_P e_\theta, \;\; e_\theta = \theta_{GFM} - \theta_{GFL} \tag{5b}$$

The power error does not appear in (5b) because $\bar{n}$ disconnects it from $G_P$. The voltage-amplitude reference is generated with the same structure [49]. The $z^{-1}$ and ZOH blocks in Fig. 1 delay the correction by one sample, which is negligible at the gains used here. The active reference drives the space-vector PWM [42] directly. Because no inner current loop exists, an angle mismatch $\Delta\theta$ at the mode transition appears as a voltage step across the coupling reactance $X$ (filter and line), producing the current transient

$$\Delta I = |I_2 - I_1| \approx \frac{2V}{X} \sin\frac{\Delta\theta}{2} \tag{6}$$

where $I_1 = (V\angle\theta - V_g)/jX$, and $I_2 = (V\angle(\theta + \Delta\theta) - V_g)/jX$. The residual mismatch at the transition is therefore the quantity to minimize. Equation (6) is the change in the steady-state current phasor with a stiff source behind $X$; the instantaneous peak can reach about twice this value because of the decaying dc component of the inductor current. The stiff-source case applies at reclosing (GFM→GFL) and to a planned GFL→GFM transfer made before the point of common coupling opens. At an unplanned islanding, the grid is already absent, and the mismatch appears mainly as a phase jump of the load voltage. Since $e_\theta$ acts only on the inactive path, it cannot destabilize the active closed loop.

## III. Synchronization Law and Mode Transition

### *A. C1: Wrapped Angle Error*

Digital controllers keep angles in $[0,2\pi)$, as the LPC blocks in Fig. 1 do. When one path wraps before the other, the raw $e_\theta$ in (5a) and (5b) jumps by $2\pi$ and disturbs the inactive integrator. The angle error is therefore wrapped to $[-\pi,\pi)$ before it is used, a step not drawn in Fig. 1.

### *B. C2: Type-2 Angle Synchronization*

With (5a), the angle error obeys $\dot{e_\theta} = \omega_g - \omega^* - k_\theta e_\theta$, where $\omega_g$ is the grid frequency that the GFL path follows. A constant difference $\omega_g - \omega^*$ therefore leaves the steady offset $e_{ss} = (\omega_g - \omega^*)/k_\theta$.

This is the normal case in grid-connected mode, where the inactive GFM path runs at its droop frequency while the active GFL path follows the grid. It does not arise for the inactive GFL path in an island, because $\theta_{pcc}$ follows the microgrid angle and (5b) contains only the correction. For a 60.1-Hz grid, a 60-Hz droop path, and $k_\theta = 10\ \mathrm{s}^{-1}$, the offset is 0.063 rad (3.6°), and (6) gives a transition current of about 0.63 p.u. for $X = 0.1$ p.u. in a planned transfer. Raising $k_\theta$ lowers the offset only in proportion: $k_\theta = 100\ \mathrm{s}^{-1}$ gives 0.36° and 0.063 p.u., but widens the noise bandwidth of the inactive path tenfold. The inactive GFM path therefore needs a type-2 law, as used in type-2 phase-locked loops [43], which adds an integral term $\eta$ to (5a):

$$\dot{\theta_{GFM}} = \omega^* + k_\theta e_\theta + \eta, \quad \dot{\eta} = k_\eta e_\theta \tag{7}$$

The error now obeys $\ddot{e_\theta} + k_\theta \dot{e_\theta} + k_\eta e_\theta = \dot{\omega_g} - \dot{\omega}^*$. A constant frequency difference leaves no offset, because the integral state absorbs it ($\eta \to \omega_g - \omega^*$). The gains follow from the chosen damping ratio and bandwidth, $k_\theta = 2\zeta\omega_b$ and $k_\eta = \omega_b^2$. The bandwidth $\omega_b$ is limited by measurement noise, as $k_\theta$ is in (5a), so the two laws are compared at equal bandwidth in Section V. The GFL angle path and the amplitude paths have no such frequency difference, so constant gains are sufficient for them.

### *C. C3: Frequency-Continuous Transition*

After the transition, the new path must also continue at the frequency of the path it replaces; otherwise, the angle error grows again at the rate $\omega_g - \omega^*$. The state $\eta$ holds that frequency difference. Let $\omega_{res}$ denote the output of the restoration integrator, i.e., the last term of (1) with its sign, which is zero in GFL mode. The state $\eta$ is transferred to it at the transition instant $t_0$; for GFL→GFM,

$$\omega_{res}(t_0^+) = \eta(t_0^-) \tag{8}$$

so the frequency difference is passed to the state of the restoration block $G_{res}$ in Fig. 1. This requires one change to the controller of Fig. 1, which resets this integrator while the restoration is inactive: in GFM mode, the integrator must instead hold its value until the restoration is activated. For GFM→GFL, the integrator is reset, as in Fig. 1, because the output of $G_{res}$ also enters the power error that drives $G_P$ in GFL mode. Its value is moved to $\eta$, so the inactive GFM path keeps its frequency. The inactive GFL path has no frequency difference to hold, so $\delta$ continues from its synchronized value, and $\bar{n}$ reconnects the power error, which then drives $\delta$ through (4). With $P^*$ retained in (1), (8) also keeps the power reference continuous: the GFM path starts the island at the frequency and power setpoint it held before islanding. The output power itself is set by the island load. It stays continuous only when the local load equals the pre-islanding export of the inverters; otherwise, the difference, which the grid was supplying, acts as a load change $\Delta P_L$ shared through droop, and the frequency settles at the value given by (10). Because the transferred states are those the inactive path already held, the switch applies no step to the angle or frequency reference.

### *D. C4: Identical Limits on Both Paths*

In the direct scheme, the references are limited only through two bounds, which are not drawn in Fig. 1: the frequency may deviate from $\omega_n$ by at most $\Delta\omega_{\max}$, and the modulation index may not exceed one. The inactive path must follow the same bounds as the active one, and its error must be computed on the limited outputs, with identical back-calculation anti-windup [44] on both paths; otherwise, its integrators wind up while tracking a reference the active path could not produce. Current limiting during the transition can then rely on the virtual-reactance and inrush methods of [19], [27], [28] without interference from the synchronization loop.

## IV. FORMULATION FOR A MICROGRID OF $N$ INVERTERS

On an island, the $N$ inverters share a common frequency $\omega$, and a load change $\Delta P_L$ is the sum of their power changes $\Delta P_i$. Equal per-unit droop gains $m_P$ are assumed in this section.

### *A. M1: Leaky Restoration Without Communication*

Secondary control usually needs communication to keep power sharing [8], [10]. In Fig. 1, each inverter instead restores the frequency locally: it integrates its own $\Delta\omega_i$, not a measured frequency, and subtracts the result from the droop term. Because Fig. 1 subtracts it at the power-error node, ahead of $G_\omega$, the block is $G_{res}(s) = k_r/(m_P s)$. The path is activated only after the power-sharing transient is over, so droop alone sets the initial sharing. This paper adds a leak $\sigma$ to this integrator. Because the inverters run on separate clocks, the internal frequency of inverter $i$ is $\omega + \varepsilon_i$, where $\varepsilon_i$ is its clock error. Hence $\Delta\omega_i = \omega + \varepsilon_i - \omega_n$, and while the path is active, the last term of (1) becomes the output of

$$\dot{\omega}_{res,i} = -k_r \Delta\omega_i - \sigma\omega_{res,i} \tag{9}$$

With the pure integrator of Fig. 1 ($\sigma = 0$), clock errors accumulate and power sharing drifts without bound while the path is active, and any difference between the activation instants of the inverters leaves a sharing error that persists until the next reset. With $\sigma > 0$ (a leaky integrator, whose tradeoffs for decentralized secondary control are analyzed in [45]) and $\rho = k_r/\sigma$, (1), (2), and (9) give in steady state, for zero-mean clock error,

$$\omega_n - \omega = \frac{m_P\, \Delta P_L}{N(1+\rho)} \tag{10}$$

$$\left|(P_i - P_i^*) - (P_j - P_j^*)\right| = \frac{1+\rho}{m_P}\left|\varepsilon_i - \varepsilon_j\right| \tag{11}$$

Restoration reduces the droop frequency deviation by a factor of $1 + \rho$, while the sharing error grows with $\rho$, so (10) and (11) select $\rho$ from the allowed frequency band and sharing tolerance. This steady state does not depend on when each inverter activates the path. A nonzero mean clock error shifts the frequency by the same amount. Applying (8) at the islanding event starts all inverters from a consistent state.

A fixed droop of $m_P/(1 + \rho)$ would give the same steady deviation as (10) and the same sharing error as (11). Leaky restoration is therefore useful only where $m_P$ cannot simply be reduced: where the droop is fixed by a primary-response requirement or by sharing with other sources, such as engine generators, the restoration lowers the steady deviation without changing the primary response. Otherwise, a smaller droop is the simpler choice.

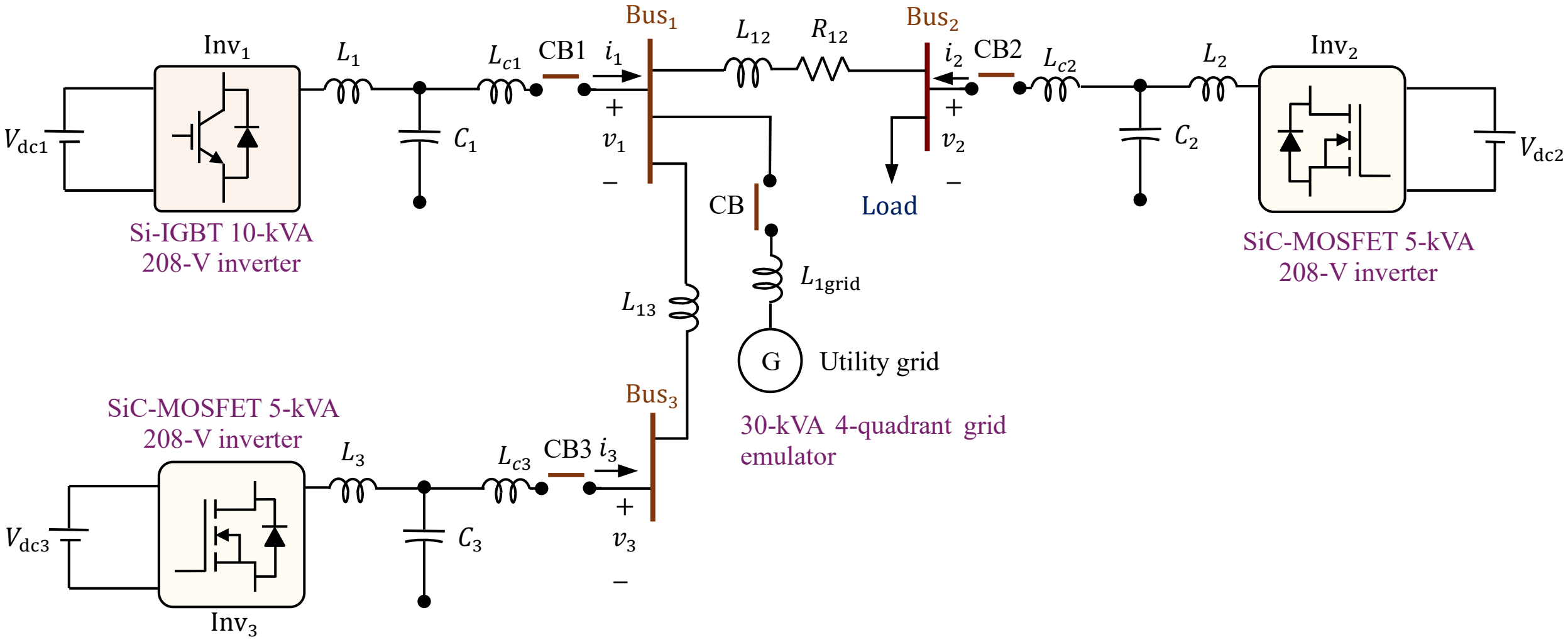

**Fig. 2**. Circuit diagram of the hardware setup, which includes an NHR 30-kVA grid emulator; one Si-IGBT-based 10-kVA inverter; two SiC-MOSFET-based 5-kVA 208-V three-phase inverters; line impedances; filters; and a switchable load.

### *B. M2: Communication-Free Resynchronization*

Before reclosing, the microgrid angle $\theta_m$ must approach the grid angle $\theta_g$ [23], [46]. The controller of Fig. 1 has no term for this purpose, so a resynchronization term $\omega_s$ is proposed here. A subset $\mathcal{S}$ of inverters that can sense the grid side of the point of common coupling adds it to the right side of (1), ahead of the node marked $\Delta\omega$ in Fig. 1:

$$\omega_{s,j} = \mathrm{sat}(K_s\,\phi), \quad \phi = \mathrm{wrap}(\theta_g - \theta_m), \quad j \in \mathcal{S} \tag{12}$$

with the saturation at $\pm\omega_{s,\max}$, a limit set within the bound of Section III-D. If $N_{\mathcal{S}}$ of the $N$ inverters belong to $\mathcal{S}$, their offset moves the microgrid frequency only by the participation factor $\alpha_{\mathcal{S}} = N_{\mathcal{S}}/N$; the other inverters absorb the rest through droop. The restoration is held at its present value during resynchronization (with the same change as in Section III-C: $G_{res}$ is held, not reset), which leaves headroom within the frequency limit. Let $\omega_{isl}$ be the island frequency before (12) is applied. With power loops much faster than (12), the angle difference settles at $(\omega_g - \omega_{isl})/(\alpha_{\mathcal{S}} K_s)$ with the time constant $1/(\alpha_{\mathcal{S}} K_s)$, so reclosing within the angle window $\Delta\theta_{\max}$ requires

$$K_s \geq \frac{|\omega_g - \omega_{isl}|}{\alpha_{\mathcal{S}}\,\Delta\theta_{\max}} \tag{13}$$

In addition, $\alpha_{\mathcal{S}}\omega_{s,\max}$ must exceed $|\omega_g - \omega_{isl}|$, so that the saturated term can still close the frequency gap. The gain must be scaled by $1/\alpha_{\mathcal{S}}$, an effect that does not appear in a single-inverter formulation. If the restoration were left active, it would oppose the offset, which is part of the $\Delta\omega$ that drives $G_{res}$, and the required gain would grow by the factor $1 + \rho$. The amplitude is matched in the same way, through an offset added to $V_n$ in (3).

Law (12) is proportional and leaves a small angle offset, unlike the type-2 law of Section III-B. This is acceptable because reclosing requires only an offset within $\Delta\theta_{\max}$, and (6) gives the resulting current.

### *C. M3: Transition Logic*

Each inverter changes mode from local measurements only:

- GFL→GFM transition on local islanding detection [37], [47], applying (8).
- Resynchronization (12) is enabled in $\mathcal{S}$ when the grid returns; the point of common coupling recloses only when $|\phi| \leq \Delta\theta_{\max}$, $|\omega_g - \omega| \leq \Delta\omega_w$, and $|V_g - V_m| \leq \Delta V_w$, where $V_g$ and $V_m$ are the grid and microgrid voltage amplitudes. The windows follow the IEEE 1547-2018 synchronization limits for the aggregate rating [48].
- GFM→GFL transition once reconnection is detected locally [38]; the GFL path is already aligned by C1–C3, so no angle or frequency step occurs.

## V. EXPERIMENTAL RESULTS AND NUMERICAL EVALUATION

### *A. Hardware Setup and Test Sequence*

The structure of Fig. 1 was tested on the three-inverter microgrid of Fig. 2, the same setup as in [49]. The results are shown in Fig. 3. The data are from the original hardware tests; the active powers in Fig. 3(a) were also reported in [49], and the line voltages in Fig. 3(b) are added here. Both are examined against the formulation of Sections II and III. The GFM paths use droop control with identical droop coefficients. The test starts after a blackout, with the utility grid unavailable.

At 11 s, Inv1 forms the voltage in GFM mode, and its breaker closes at 26 s to feed a 0.95-kW load. Inv2 also starts at 11 s, is connected at 71 s, and remains in standby. At 86 s, Inv2 begins to inject power in GFL mode, with its set point adjusted automatically to the power that its GFM path would supply under droop. At 135 s, the GFM path of Inv2 is engaged. The load is increased by 0.5 kW to 1.45 kW at 148 s. Inv3 starts at 36 s, is connected at 185 s, and injects 0.5 kW in GFL mode from 201 s.

### *B. Hardware Results*

After 86 s, the power of Inv2 rises and that of Inv1 falls with a time constant of about 10 s, until each supplies about 0.48 kW, half of the load (Fig. 3(a)). Because the active GFL path of Inv2 now delivers the droop power, its inactive GFM path runs at the microgrid frequency. The frequency difference in Section III-B is therefore zero, and (5a) leaves no angle offset, even with the constant gains of Fig. 1. Accordingly, the GFL→GFM transition at 135 s appears only as a brief power deviation of about 0.04 kW in each inverter, after which both return to their previous values.

After the load step at 148 s, Inv1 and Inv2 each supply about 0.73 kW, as expected from (1) with identical droop coefficients. The connection of Inv3 at 185 s causes a short transient of about 0.09 kW. When Inv3 injects 0.5 kW from 201 s, the two GFM inverters share the remaining load equally at about 0.47 kW each. After the initial buildup, the voltage amplitudes stay close to the rated peak of 294 V throughout these events (Fig. 3(b)).

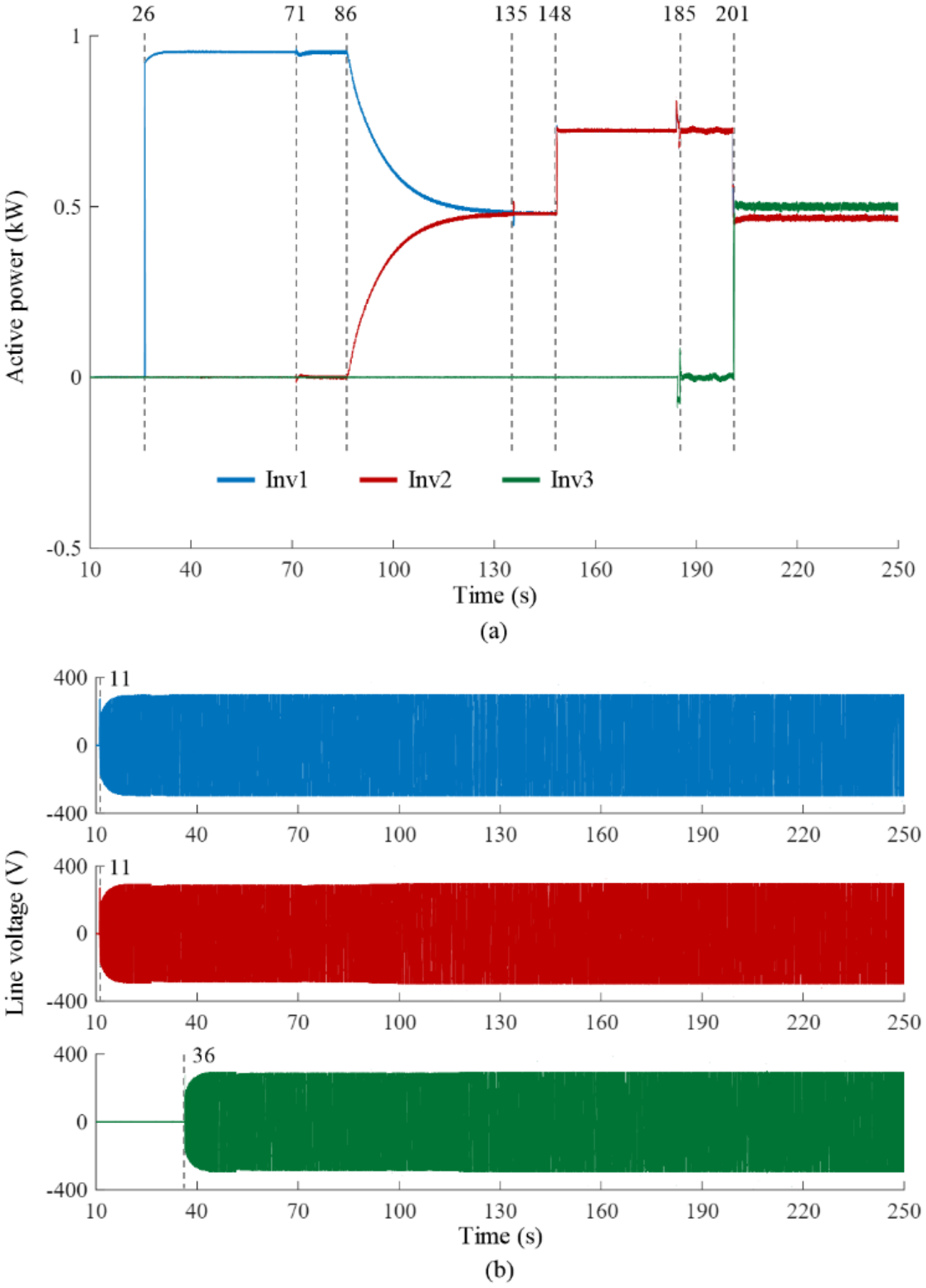

**Fig. 3**. Measured black start of the microgrid in Fig. 2, ending with Inv1 and Inv2 in GFM mode and Inv3 in GFL mode: (a) active powers; (b) line voltages of Inv1, Inv2, and Inv3 (top to bottom) in the same test. Dashed lines mark the events: Inv1 and Inv2 start (11 s); Inv1 feeds the 0.95-kW load (26 s); Inv3 starts (36 s); Inv2 is connected (71 s), injects power in GFL mode (86 s), and changes to GFM mode (135 s); the load increases to 1.45 kW (148 s); Inv3 is connected (185 s) and injects 0.5 kW in GFL mode (201 s).

This test confirms the synchronized paths, the GFL→GFM transition, and droop sharing on hardware. It does not exercise the type-2 law (7) or the state transfer (8), because the two paths of Inv2 are at the same frequency, or the resynchronization law (12), because the grid is absent. The leak in (9) is not part of the tested controller.

### *C. Numerical Evaluation of the Proposed Laws*

The cases not covered by the test are evaluated by solving the equations numerically in per unit on the 5-kVA, 208-V, 60-Hz base of [36]. Each inverter is an averaged voltage source of 1 p.u. behind $X = 0.1$ p.u. and $R = 0.01$ p.u., with $m_P = 0.6$ Hz/p.u. and a 10-ms power-measurement filter; the island load draws constant power. The restoration (9) uses $\sigma = 1\ \mathrm{s}^{-1}$ and is activated 2 s after each load change, when the power-sharing transient is over. The gains $k_\theta = 10\ \mathrm{s}^{-1}$ (type-1) and $k_\theta = 6.67\ \mathrm{s}^{-1}$, $k_\eta = 22.2\ \mathrm{s}^{-2}$ (type-2, $\zeta = 0.707$) give the same noise bandwidth of 2.5 Hz. PWM, the voltage loop (3), the dynamics of the GFL power loop, and the limits of C4 are not included.

One inverter delivers 0.5 p.u. to a stiff 60.1-Hz grid when it changes from GFL to GFM. With the type-1 law, the angle steps by 3.6°. The steady-state phasor change is 0.63 p.u., as (6) predicts, but the instantaneous change peaks at 1.12 p.u., or 1.8 times (6), because of the dc component, and the output power briefly reverses to −0.61 p.u. On a 59.9-Hz grid, the step has the opposite sign and the current itself peaks at 1.62 p.u., above the inverter rating. The type-2 law removes the angle step. Without (8), however, the 0.1-Hz frequency difference still moves the power through droop from 0.5 to 0.33 p.u. With (8), neither current nor power changes.

Four inverters, each delivering 0.5 p.u., are islanded from the 60.1-Hz grid with a total load of 3 p.u., so $\Delta P_L$ is 1 p.u. Each inverter moves to 0.75 p.u. The frequency falls from 60.1 to 59.95 Hz and settles at 59.97 Hz with $\rho = 4$, the 0.03-Hz deviation given by (10). If the restoration integrator were reset at the transition, as in the controller of Fig. 1, the frequency would first fall to 59.85 Hz. When the load equals the 2-p.u. export instead, the power does not change, and the frequency returns to 60 Hz.

Angle wrapping is tested with sampled angles in GFL mode at the same 0.1-Hz difference. With the wrapped error, the offset is 3.6° for type-1 and zero for type-2. With the raw error, neither law stays locked: the $2\pi$ jumps cancel the average correction, and the inactive path slips by full turns. The wrapped error is therefore necessary with either law.

The load of the four-inverter island steps by 2 p.u., half of the total capacity. The steady deviation falls from 0.3 Hz with $\rho = 0$ to 0.06 Hz with $\rho = 4$ and 0.03 Hz with $\rho = 9$, as given by (10). Restoration does not reduce the initial deviation: the frequency first drops by the full 0.3 Hz, because droop acts alone until the restoration is activated. If one inverter activates it 0.1 s before the other three, the pure integrator with $k_r = 4\ \mathrm{s}^{-1}$ leaves a sharing error of 0.18 p.u. that does not decay, whereas the leaky integrator returns all four to equal power. A 5-mHz (83-ppm) clock mismatch between two inverters causes a sharing error of 0.042 p.u. with $\rho = 4$ and 0.083 p.u. with $\rho = 9$, as given by (11).

For resynchronization, the grid returns at 60 Hz while the island runs at 59.97 Hz, as after the unplanned islanding, with an initial angle difference of 60°. By (6), a window $\Delta\theta_{\max}$ of 1.5° limits the reclosing current to 0.26 p.u. For this window, (13) gives $K_s$ = 28.8 $\mathrm{s}^{-1}$ with one grid-sensing inverter and 7.2 $\mathrm{s}^{-1}$ with four. With the restoration held, both cases settle at 1.5°, after 8.3 s and 1.5 s, respectively; the time is set mainly by the saturation limit, $\omega_{s,\max} = 0.2$ Hz.

With the restoration left active, four sensing inverters settle at 7.5°, larger by the factor $1 + \rho$ and outside the window, and a single sensing inverter never synchronizes because the saturated offset cannot close the frequency gap. The limit cannot simply be raised: a single sensing inverter takes additional load while it moves the island frequency, and with the 0.2-Hz limit it already rises from 0.75 to 1.0 p.u. The power headroom of the sensing inverters therefore bounds $\omega_{s,\max}$ in (12).

## VI. CONCLUSION

The mode transitions of Control-Sync on the direct control scheme have been analyzed, and a type-2 synchronization law with frequency-state transfer has been formulated. Because the direct scheme has no inner current loop, the angle offset left by the type-1 law has been shown to appear directly as a transition current. In the numerical evaluation, the proposed law has reduced the peak current change at a planned transition from 1.12 p.u. to zero. The method has also been extended to $N$ inverters without communication, where the restoration ratio has been found to set the tradeoff between frequency deviation and power sharing, and the participation factor to set the resynchronization gain. With this gain, the restoration has had to be held during resynchronization to reach the reclosing window. On a three-inverter hardware setup, the synchronized paths have provided a GFL→GFM transition with a power deviation of only about 0.04 kW, followed by equal droop sharing.

Future work will include hardware validation of the type-2 law, the frequency-state transfer, the leaky restoration, and the resynchronization law. The formulation can also be extended to inverters with unequal ratings and droop gains, and to microgrids that include synchronous generators. Other topics are the selection of the grid-sensing inverters and the behavior of the synchronized paths during faults and current limiting.

## ACKNOWLEDGMENT

The author gratefully acknowledges the invaluable assistance of Dr. Fahmid Sadeque, currently with the Pacific Northwest National Laboratory (PNNL), in collecting the experimental data for this study. The data collection was facilitated by the Grid of Nanogrid (GNG) hardware setup developed at Kansas State University and funded by the National Science Foundation (NSF) Major Research Instrumentation (MRI) Program under Grant ECCS 1920266.